\documentclass[submission,copyright,creativecommons]{eptcs}
\providecommand{\event}{\textsc{acl2} 2026} 

\usepackage{iftex}
\usepackage{graphicx}
\usepackage{amssymb}
\usepackage{amsmath}
\usepackage{amsfonts}
\usepackage{mathtools}
\usepackage{amsthm}
\usepackage{afterpage}

\ifpdf
  \usepackage{underscore}         
  \usepackage[T1]{fontenc}        
\else
  \usepackage{breakurl}           
\fi

\usepackage{soul,color}

\definecolor{CodeColor}{rgb}{0,0.0,0.7}
\definecolor{CommentColor}{rgb}{0.6,0.0,0.6}
\definecolor{OutColor}{rgb}{0.0,0.0,0.0}
\definecolor{URLcolor}{rgb}{0.0,0.3,0.8}
\definecolor{URLdarkcolor}{rgb}{0.0,0.0,0.6}
\definecolor{ErrorColor}{rgb}{1.0,0.0,0.0}
\definecolor{SymColor}{rgb}{0.0,0.5,0.0}
\definecolor{LightGray}{gray}{0.7}
\definecolor{LightBlue}{rgb}{0.7,0.7,1.0}
\definecolor{LightRed}{rgb}{1.0,0.7,0.7}
\definecolor{LightGreen}{rgb}{0.5,1.0,0.5}
\definecolor{LightMagenta}{rgb}{1.0,0.5,1.0}
\definecolor{MediumRed}{rgb}{0.8,0.0,0.0}
\definecolor{MediumGreen}{rgb}{0.0,0.7,0.0}
\definecolor{MediumMagenta}{rgb}{0.7,0.0,0.7}
\definecolor{DarkMagenta}{rgb}{0.5,0.0,0.5}
\definecolor{DarkGreen}{rgb}{0.0,0.5,0.0}
\definecolor{DarkRed}{rgb}{0.6,0.0,0.0}
\definecolor{DarkBlue}{rgb}{0.0,0.0,0.7}
\definecolor{anscolor}{rgb}{0.0,0.4,0.2} 
\definecolor{red}{rgb}{0.8,0.0,0.0}
\definecolor{teal}{rgb}{0.0,0.65,0.88}

\newcommand{\code}[1]{\texttt{\color{CodeColor}#1}}

\newcommand{\codetabs}{xx\=xx\=xx\=xx\=xx\=xx\=xx\=xx\=xx\=xx\=xx\=}
\newenvironment{xcode}{%
  \tt\color{CodeColor}\begin{tabbing}\codetabs\+\kill}{\end{tabbing}}

\newenvironment{SmallCode}{
  \tt\small\color{CodeColor}\begin{tabbing}\codetabs\+\kill}{\end{tabbing}}
\newenvironment{FootCode}{
  \tt\footnotesize\color{CodeColor}\begin{tabbing}\codetabs\+\kill}{\end{tabbing}}

\newcommand{\xcomment}[1]{{\color{CommentColor}\%~\textrm{#1}}} 

\newcommand{\lcomment}[1]{{\color{CommentColor};~\textrm{#1}}}  

\newcommand{\tuple}[1]{\{#1\}}

\newcounter{erlprompt}

\newcommand{\hide}[1]{}

\newcommand{\ansurl}[1]{\texttt{\color{URLcolor}\underline{{\color{anscolor}\url{#1}}}}}

\usepackage{hyperref}
\newcommand{\basehref}{https://www.students.cs.ubc.ca/\~cs-418/2025-2}
\newcommand{\hrefc}[2]{{\color{URLcolor}\textsf{\href{#1}{\underline{#2}}}}}

\newcommand{\urlc}[1]{{\color{URLcolor}\underline{\textsf{\url{#1}}}}}
\newcommand{\courseurl}[1]{{\color{URLcolor}\underline{\textsf{\url{\basehref/#1}}}}}

\newlength{\fillInLineSpace}
\newcommand{\smbrad}{https://www.cs.ubc.ca/people/susanne-bradley}

\definecolor{huh}{rgb}{0.7,0.0,0.7}

\title{Erlang in ACL2: A Continuation-Passing Style Evaluator}
\author{Kuter Bora
\institute{Max Planck Institute for Security and Privacy\\
Bochum, Germany}
\email{kuter.bora@mpi-sp.org} %
\and
Mark R. Greenstreet
\institute{Department of Computer Science\\
  The University of British Columbia\\
  Vancouver, Canada}
\email{mrg@cs.ubc.ca}
}

\newcommand{\titlerunning}{Erlang in ACL2}
\newcommand{\authorrunning}{K. Bora, M.R. Greenstreet}

\hypersetup{
  bookmarksnumbered,
  pdftitle    = {\titlerunning},
  pdfauthor   = {\authorrunning},
  pdfsubject  = {EPTCS}, 
}

\begin{document}
\maketitle

\begin{abstract}
We present an evaluator in ACL2 for Erlang, a functional language for concurrent programming. The evaluator is written in two parts: an AST evaluator and a scheduler. The AST evaluator uses continuation-passing style. At each point in an execution, each process has a current continuation that holds all state needed for further execution of the process. Thus, the global state of an Erlang program is a mapping from Erlang process identifiers to their continuations. The scheduler provides a non-deterministic interleaving of processes between globally visible actions such as process spawns and message sends and receives. We demonstrate the evaluator by proving some properties of a few simple Erlang programs.
\end{abstract}

\section{Introduction}\label{intro}

``\textit{Erlang is a concurrent language consisting of communicating components where the components are written in a functional language.}'' \cite{armstrong2007history}.
Erlang supports concurrent computing by providing lightweight processes
that communicate through message passing.
Erlang has been widely used, especially for telecommunications applications --
see https://erlang-companies.org.

There are many static analysis tools for Erlang, including Dialyzer~\cite{sagonas2005experience}, a linter;
Typer~\cite{lindahl2005typer}, a type annotation tool; and Wrangler~\cite{li2008refactoring}, a refactoring tool. 
The only other theorem proving approach to verification of Erlang programs that we are aware of is
the Erlang Verification Tool (EVT)~\cite{fredlund2003verification} which is a language specific (i.e.\ Erlang)
proof assistant based on the $\mu$-calculus.

Using continuations with ACL2 has several motivations.
First, continuations provide a unified approach for modeling concurrency, communication, and exceptions.
Second, ACL2 offers a high degree of proof automation.
These two properties appear to be a good fit for reasoning about Erlang programs.
Erlang is often used for systems with stringent reliability requirements, including fault tolerance.
Being able to formally verify such software can contribute to reliability.
Like ACL2, Erlang is an untyped, functional language -- there is a natural semantic match.
Finally, Erlang is used in industrial development environments including dynamic updates to running code.
There is a need to be able to quickly re-verify systems when the code is changed;
thus, verification is not a once-and-done, but a process that needs to be included in regression tests,
an area where ACL2 excels.

This paper presents our initial foray into using ACL2 and continuations to reason about Erlang programs.
Our contributions are:
\begin{itemize}
  \item An Erlang to ACL2 translator.  We use the front-end of the Erlang compiler to generate abstract syntax
    trees that are then output in ACL2 syntax for use by our evaluator.
  \item A continuation passing style evaluator for these ASTs.
  \item Two examples to demonstrate that our method works end-to-end: showing that a simple, recursive function
    for computing the sum of natural numbers up to \code{N} returns the same value as the closed-form formula;
    and a parallel implementation of reduce.  These examples both show that our evaluator works both to
    run Erlang code and to provide a semantics for reasoning about it.  They also point to the next steps
    for this line of research.
\end{itemize}

\section{Background and Related Work}\label{sec:relwk}

\subsection{Erlang}\label{sec:relwk.erlang}
Erlang is a language for concurrent programming using message passing where individual
processes are defined functionally~\cite{armstrong2007history}.
In other words, it's a functional language extended with operations for spawning processes
and sending and receiving messages.
Erlang makes extensive use of pattern matching.
For example, to compute the sum of the first \code{n} natural numbers, one can write:
\begin{SmallCode}
  sum\_of\_nats(0) -> 0;\\
  sum\_of\_nats(N) when is\_integer(N), 0 < N ->\\
  \>N + sum\_of\_nats(N-1).
\end{SmallCode}
Functions are defined as a list of clauses separated by semicolons.
Each clause has a pattern for each argument.
In the definition of \code{sum\_of\_nats} above, there are two clauses:
\code{sum\_of\_nats(0)} matches when the value of \code{N} is 0; and
\code{sum\_of\_nats(N) when \textrm{\ldots}} matches when the value of \code{N} is
a positive integer. If \code{sum\_of\_nats} is called with an argument that is not
a natural number, then it throws a \code{function\_clause} exception.

The spawn function in Erlang, \code{spawn(F)} creates a new process, returns the
Erlang pid for the process to the caller of spawn, and executes \code{F} in the
child process.  \code{F} is a function of no arguments -- data can be passed to
the child process by lambda capture.  When \code{F} returns, the return value
is discarded and the child process exits.  There are several variants on the spawn
call that take additional arguments; see the
\hrefc{https://www.erlang.org/doc/apps/erts/erlang.html\#spawn/1}{Erlang documentation}
for more details.
\par\noindent%
Messages are sent with a send expression:\\
\rule{2em}{0ex}\code{DestinationPid~!~ValueToBeSent.}\\
\par\noindent%
Receive expressions have the form:
\begin{SmallCode}
  receive\+\\
    Pattern1 -> Expr1;\\
    Pattern2 -> Expr2;\\
    \textrm{\ldots}\-\\
  end.
\end{SmallCode}
where each expression can use the values of variables bound by the corresponding pattern.
Message delivery is reliable as with TCP-IP.
Each process has a message queue.
For any two (not necessarily distinct) pids, \code{pid1} and \code{pid2},
Erlang guarantees the messages sent from \code{pid1} to \code{pid2} are enqueued
in \code{pid2}'s message queue in the order that they were sent by \code{pid1}.
When a \code{receive} expression is evaluated, messages in the queue are matched
against the patterns of the \code{receive} from the oldest message to the newest.
For each message, the patterns are matched from top to bottom.
Erlang provides no other ordering guarantees.
If no message matches, a \code{receive} blocks until such a message is received.
Erlang provides time-outs to prevent indefinite blocking and priority
messages that can be delivered before regular messages that arrived earlier;
we don't discuss time-outs or priority messages further in this paper.

Figure~\ref{fig:procx} shows a simple example of Erlang processes.
First, we will decode the syntax for readers who are new to Erlang.
In Erlang, identifiers that start with a capital letter are variables,
and those that start with a lowercase letter are atoms;
an Erlang atom is analogous to a Lisp symbol.
An expression of the form\\
\rule{2em}{0ex}\code{Pattern~=~Expression}\\
is a pattern match.  If the pattern matches, free variables in \code{Pattern} will be bound
to the value of the term in \code{Expression} to which they matched.
The pattern \code{[X, Y | Rest]} matches any list with two or more elements,
binding \code{X} and \code{Y} to the first two elements and \code{Rest} to
the possibly empty remainder of the list.
If a variable in \code{Pattern} is already bound to a value, then the corresponding term
in \code{Expression} must have the same value.
A comma-separated sequence of expressions is like a Lisp \code{progn}.
The value of the list of expressions is the value of the last expression in the sequence.
An Erlang tuple can be written as \code{\tuple{A, B, C}};
tuples are often used to represent a fixed number of heterogeneous data values.
An Erlang lambda expression is written as
\begin{SmallCode}
  fun\=(ArgsPattern1) -> Body1;\\
     \>(ArgsPattern2) -> Body2;\\
     \>\textrm{\ldots}\\
  end
\end{SmallCode}

\begin{figure}\begin{center}
  \begin{SmallCode}
    add\_pairs(NumberList) ->\\
    \>WorkerPid = spawn(fun() -> server(none) end),\\
    \>Result = helper(WorkerPid, NumberList),\\
    \>WorkerPid~!~exit,\\
    \>Result.\\
    \rule{0em}{0ex}\\
    server(Left) -> \xcomment{a simple reactive process}\\
    \>receive  \xcomment{receive two numbers and send their sum back to the requester}\\
    \>\>X when (Left == none), is\_number(X) ->\\
    \>\>\>server(X);\\
    \>\>\tuple{Requester, Right} when is\_number(Right) ->\\
    \>\>\>Requester~!~Left + Right,\\
    \>\>\>server(none);\\
    \>\>exit -> exit\\
    \>end.\\
    \rule{0em}{0ex}\\
    helper(WorkerPid, [X, Y | Rest]) ->\\
    \>WorkerPid~!~X,\\
    \>WorkerPid~!~\tuple{self(), Y},\\
    \>receive Sum -> [Sum | helper(WorkerPid, Rest)] end;\\
    helper(\_, []) -> [].  \xcomment{empty list, nothing to do}\\
  \end{SmallCode}
  \caption{An example of Erlang Processes}\label{fig:procx}
\end{center}\end{figure}

The function \code{add\_pairs(NumberList)} takes a list (of even length) of
numbers, treats it as a list of pairs, and returns a list of the sums of each pair.
For example,\\
\rule{2em}{0ex}\code{add\_pairs([1,2,3,4,5,6,7,8]) -> [3,7,11,15]}.\\
The function \code{server} implements a reactive process.
It waits to receive a request, handles the request, and unless the request is \code{exit},
it makes a recursive call to await the next request.
By design, the server function can handle an arbitrary number of requests without exiting.
We can't prove termination of \code{server} because it may not terminate.
We address this in Section~\ref{sec:implement.fuel}.
The \code{server} function is tail-recursive to avoid stack overflow;
The Erlang compiler is required to perform tail-call elimination.

Spawn, send, receive, and exit are not applicative.
For example, the ordering of operations by different processes is non-deterministic,
as is the ordering of message delivery for messages from different processes.
Consider Figure \ref{fig:x}. We can evaluate\\
\rule{2em}{0ex}\code{add\_pairs\_nd(lists:seq(1, 1000000)) == add\_pairs\_nd(lists:seq(1, 1000000)).}\\
and find that it often evaluates to \code{false}.
This clearly violates referential transparency.
This is because the order in which \code{server} receives messages from
each of the two processes calling \code{helper} is unspecified.
\begin{figure}\begin{center}
\begin{SmallCode}
  add\_pairs\_nd(NumberList) ->\+\\
    MyPid = self(),\\
    {List1, List2} = lists:split(length(NumberList) div 2, NumberList),\\
    WorkerPid = spawn(fun() -> server(none) end),\\
    spawn(fun() -> MyPid~!~helper(WorkerPid, List1) end),\\
    spawn(fun() -> MyPid~!~helper(WorkerPid, List2) end),\\
    Result = receive Sum1 -> Sum1 end ++ receive Sum2 -> Sum2 end,\\
    WorkerPid~!~exit,\\
    Result.
\end{SmallCode}
  \caption{Adding pairs in parallel.}\label{fig:x}
\end{center}\end{figure}

While Erlang processes are non-applicative,
they provide a simple and elegant logical story
for files and other operating services.
To model processes and their related operations in our evaluator,
we use continuations as described below.
\par\noindent%
For a more complete introduction to Erlang see \cite{erlang-quick-start,hebert2013lyse,armstrong2013book}.

\subsection{Continuation Passing Style}
Continuation Passing Style (CPS) provides a very general method for describing computations, including concurrent processes, sending and receiving of messages,
and exceptions as well as expression evaluation, control flow, and assignments.
A continuation is a function that says ``what to do next''~\cite[p.~2]{appel2007}.
In a CPS program, each continuation, \code{C}, performs a single action to get a new value
and calls the next continuation with that value.
A terminal continuation just returns the value with which it was called.

\renewcommand{\floatpagefraction}{0.8}

\begin{figure}\begin{center}
  \begin{SmallCode}\-\kill{}xx\=xx\=xx\=xx\=xx\=xx\=xx\=xx\=xx\=xx\=xx\=xx\=\+\kill
    sum\_of\_nats\_cps(N, C0) ->\\
    \>C1 = \=fun\=xx\=xx\=xx\=\kill
    \>C1 = \>fun(true) -> C0(0); \xcomment{N == 0}\\
    \>     \> \>(false) -> \xcomment{N /= 0}\\
    \>     \> \>\>C2 = \=fu\=C3 = \=fu\=\kill
    \>     \> \>\>C2 = \>fun(true) -> \xcomment{is\_integer(N) and (0 < N)}\\
    \>     \> \>\>     \>\>C3 = \>fun(Sum\_N\_minus\_1) ->\\
    \>     \> \>\>     \>\>     \>\>Val = N + Sum\_N\_minus\_1,\\
    \>     \> \>\>     \>\>     \>\>C0(Val)\\
    \>     \> \>\>     \>\>     \>end,\\
    \>     \> \>\>     \>\>Val = N-1,\\
    \>     \> \>\>     \>\>sum\_of\_nats\_cps(Val, C3)\\
    \>     \> \> \>    \>end,\\
    \>     \> \>\>C4 = \>fun(N\_is\_integer) ->\\
    \>     \> \>\>     \>\>C5 = \>fun(N\_is\_pos) ->\\
    \>     \> \>\>     \>\>     \>\>Val = N\_is\_integer and N\_is\_pos,\\
    \>     \> \>\>     \>\>     \>\>C2(Val)\\
    \>     \> \>\>     \>\>     \>end,\\
    \>     \> \>\>     \>\>Val = 0 < N,\\
    \>     \> \>\>     \>\>C5(Val)\\
    \>     \> \>\>     \>end,\\
    \>     \> \>\>Val = is\_integer(N),\\
    \>     \> \>\>C4(Val)\\
    \>     \>end,\\
    \>Val = N == 0,\\
    \>C1(Val).
  \end{SmallCode}
  \caption{Sum of the natural numbers up to \code{N} in Continuation Passing Style}\label{fig:sum-cps}
\end{center}\end{figure}

As an example, Figure~\ref{fig:sum-cps} shows a CPS version of the \code{sum\_of\_nats} function.
Functions \code{C1} through \code{C5} are continuations.
To see how CPS ``works'',
consider the execution of \code{sum\_of\_nats\_cps(N)} when \code{N=0},
when \code{N} is a positive integer, and when \code{N} is not a natural number.

Each continuation is called with the value computed by the previously executed continuation;
performs an operation, i.e., it updates \code{Val}; and then calls the next continuation.
The actual parameter for each call is either a constant or a single variable, no complicated expressions.
This makes control flow explicit.
Furthermore, each continuation has all of the data needed for the rest of the computation.
In Figure ~\ref{fig:sum-cps}, results from previous continuations that are needed in the future
are part of each function's closure.
Of course, ACL2 does not support higher-order functions;
Section~\ref{sec:implement.ast} describes our implementation.

Continuations provide a unified way to model concurrency, communication, and exceptions,
as well as modeling ``ordinary'' sequential computation.
Because a continuation holds all of the information needed for the rest of the computation,
we can represent a collection of concurrently executing processes as a mapping from each pid
to its current continuation. When a process is preempted or blocked, its current continuation
is simply returned to the scheduler. When the process is run again, it just resumes at that
continuation. Exceptions are also simple -- if an operation throws an exception, the value
that it passes to the next continuation is tagged as being an exception.
A continuation for an exception handler chooses from a set of possible successors
depending on whether or not an exception was encountered, and if so, whether or not
this continuation has a handler that matches the exception.
If a continuation cannot handle an exception, it just passes it to its successor.

\subsection{Related Work}\label{sec:relwk.relwk}
The most closely related work that we know of is Tur\'{a}n \textit{et al.}~\cite{turan2025deriving}
that derives an interpreter for Core Erlang~\cite{carlsson2001core}.
For historical and pragmatic reasons, Erlang has a significant amount of syntactic sugar.
Core Erlang is a desugared variant of Erlang to which Erlang code can be readily translated.
The goal of Tur\'{a}n \textit{et al.}\ is roughly the dual of what we have done:
given an operational semantics for Core Erlang~\cite{bereczky2023frame}, they automatically
generate an interpreter in Haskell;
in contrast, we present an evaluator for Erlang which gives it a semantics for reasoning about
Erlang programs in ACL2.

Using evaluators to define the semantics of a language is common practice in ACL2, including
the JVM~\cite{liu2004jvm}, Verilog~\cite{Slobodova11},
and the x86 instruction set~\cite{goel2017engineering}.
In~\cite{manolios2003partial}, Manolios and Moore present a way to introduce non-terminating,
tail-recursive functions into ACL2 as partial (i.e.\ constrained) functions. The functions
leave the behaviour of the function unspecified in the case of non-termination. They then
show how an induction schema can be introduced based on these definitions.
Greve builds on~\cite{manolios2003partial} in~\cite{greve2009assuming} and shows a construction
to introduce induction schema for tail-recursive functions where the induction schema follows
the structure of the function definition. Greve uses a continuation-passing style evaluator
to extend this approach to arbitrary recursive functions.
\cite{greve2009assuming} does not explore the use of continuations to model \emph{concurrent}
software, which is the focus of this paper.

\section{The CPS Evaluator}\label{sec:implement}

Our Erlang-to-ACL2 translator uses the components of the Erlang compiler
that are provided by the standard Erlang library, OTP.
The scanner, \code{erl\_scan:string(String)}, attempts to tokenize a \code{String},
returning a list of tokens if successful.
The parsers, \code{parse\_exprs(Tokens)} and \code{parse\_form(Tokens)} from the
\code{erl\_parse} module attempt to parse a list of tokens for a list of Erlang expressions or for an Erlang term respectively,
returning the corresponding ASTs if successful.
Forms include module attributes and function definitions.
In short, expressions are Erlang code that can be evaluated,
while forms define entities such as functions in the logical world.

\par\noindent For example: \code{parse\_exprs} of  \code{"2 + 2."} becomes\\
\rule{2em}{0ex}\code{[\{:op, \_, '+', \{:integer, \_, 2\}, \{:integer, \_, 2\}\}]}.

Having parsed Erlang into an AST, we then define a fixtype in ACL2 that models it.
The Erlang and ACL2 ASTs are almost one-to-one equivalent:
for example, the ACL2 equivalent for "2 + 2." is \code{(:binop + (:integer 2) (:integer 2)))}.
There are two exceptions. First, \code{erl\_parse} represents some lists (function arguments, tuple elements) as Erlang lists, \code{[ast1, ast2 ...]} rather than as parsed Erlang lists \code{\{cons, ast1, \{cons, ast2, ...\}\}}. We normalize the ASTs to match the latter case. Second, \code{erl\_parse} represents all function calls with the \code{call} keyword.
The type of a \code{call} expression can be determined statically, so, for ease of implementation, we tag each \code{call} as a local, remote, or fun call.
Currently, we support Erlang's primitive types other than maps and floats; binary operations; match statements; \code{if}, \code{case-of}, and \code{try-catch} expressions; \code{fun} expressions (closures); calls to local and remote functions and \code{fun}s; and send and receive expressions.
We have partial support for \code{spawn};
for the examples in this paper, we construct the ACL2 representations
of Erlang pids as needed in theorem statements or AST evaluation.

Definitions of modules and function definitions closely follow the Erlang equivalent.
In our ACL2 representation, an Erlang module is a \code{defprod} containing its attributes and function definitions. An Erlang logical world is defined as a map from module names to modules.
The module \texttt{erl\_to\_acl2.erl} provides functionality for parsing Erlang expressions and modules to their ACL2 equivalents. Our current implementation of the parser does not support importing or exporting efunctions. Until support is added, module attributes need to be constructed manually. Functions defined in other modules can be called as \code{mod:f(X, Y, Z)} or can be imported as \code{-import(mod, [f/3])} and called locally.

The ACL2 evaluator consists of two parts: an AST evaluator that interprets an AST within the context of a single Erlang process,
and a scheduler that interleaves the computations of multiple processes.
The remainder of this section describes this design in more detail.

\subsection{Processes, Scheduling, and Traces}
A continuation is often defined as a closure that performs the next operation of the program and then invokes the continuation for the rest of the program; see Figure~\ref{fig:sum-cps} for an example.
Such a representation uses function-valued variables.
To represent this in ACL2, we use lists of continuations.
The head of the continuation list is the next operation to be performed,
and the tail of the list is the continuation for the rest of the program.
If the continuation list is empty, then the computation terminates.

We model the execution of an Erlang program as a trace~\cite{Dill88, Peng2019-async}.
A trace is a sequence of states where each state is a mapping from process identifiers
to the current continuation list for that process.
As described later in this section, the process state also includes
an inbox and outbox for messages and a logical world.
When the scheduler takes an action, it can deliver a
pending message to a process, or it can continue the execution of a process.
When a process executes, the evaluator interprets its continuations until
either the process exits or until it performs a \code{receive} operation.
When the AST evaluator encounters a \code{receive} expression,
it returns the current continuation to the scheduler.
This continuation includes per-destination lists of messages
that were sent during this execution segment.
There is a separate message-send queue for each destination pid to implement Erlang's message ordering guarantees.

To model non-determinism, we describe the scheduler as a constrained
function using an encapsulation.  In the present implementation, the
only fairness condition that we ensure is that if there is a non-stuttering action available, the scheduler will choose some non-stuttering action. Theorems about Erlang programs must hold for all possible schedules that satisfy this very weak condition.
Using \code{defattach}, one can provide an executable scheduler for the abstract version described above.
This allows our evaluator to be used both to execute Erlang programs and to reason about them.

We plan to strengthen this to require weakly fair scheduling:
if a process is runnable, then it will eventually be selected to run,
or the process will be terminated. Likewise, if a message is pending delivery, then it will eventually be selected to be delivered, or the destination process will exit.
If no processes fail during execution, then weak-fairness captures Erlang semantics.
We note that Erlang excels for implementing fault-tolerant systems -- a process could
fail due to hardware or other failures that are not properties of the code.
Stronger fairness guarantees would be needed to reason about recovery from such failures;
That is beyond the scope of the work described in this paper.

The current \code{spawn} is an ACL2 function that needs to be invoked to create all Erlang
processes before evaluation begins -- no new processes can be spawned during evaluation.
We are currently completing support for \code{spawn} calls during AST evaluation.
Spawning a process requires finding an unused pid to assign to the new process.
This is a globally visible action, because any other process can see that a new process has come into existence (e.g., with the \code{erlang:processes()} built-in function),
and could, for example, send messages to it.
Therefore, the Erlang spawn will need to pass control back to the scheduler,
similar to \code{receive}.

\subsection{The AST evaluator}\label{sec:implement.ast}
Within a single process, Erlang is an almost purely functional language.
As described in Section~\ref{sec:relwk.erlang},
referential transparency is trivially violated by message passing.
To model execution within a single process, we use continuation passing
style evaluation of an abstract syntax tree (AST).
Figure~\ref{fig:sum-cps} implements continuations using closures.
Our evaluator constructs a list of these continuations, where each continuation is
a tag-sum data structure~\cite{fty:deftagsum}.
Each continuation performs a single primitive Erlang operation,
and then the next continuation in the list is evaluated with the result.
For each class of Erlang operations --  e.g.~binary operations, unary operations,
case expressions, receive expressions, function calls, etc.~--
the corresponding product structure (see~\cite{fty:defprod}) has fields according
to the data needed by the operation.
Figure~\ref{fig:eval-cont} illustrates this by showing a somewhat
simplified evaluation of the AST corresponding to\\
\rule{2em}{0ex}\code{(X + Y) * (receive Z -> Z end)}.
\begin{figure}[p]\begin{center}
  \begin{FootCode}
    \xcomment{Initialize \code{ContTail} and \code{C1} for an example of evaluation with continuations.}\\
    ContTail = \textrm{\color{black}whatever follows the evaluation of \code{(X + Y) * (receive Z -> Z end)}.}\\
    C1 = (cont-expr :expr (ast '((X + Y) * (receive Z -> Z end)))).\\
    \textrm{\color{black}Initial continuation list: \code{(list* C1 ContTail)}.}\smallskip\\

    eval\_cont\_list((list* C1 ContTail) EState) $\rightarrow$ \lcomment{\code{C1.tag = 'expr}}\rule{0em}{3.5ex}\\
    \>(let (\=(C2 (cont-expr :expr (ast '(X + Y))))\\
    \>      \>(C3 (cont-binop1 \=:op '*\\
    \>      \>                 \>:right\_expr (ast '(receive Z -> Z end))\\
    \>      \> (NewState (update-estate->val EState 'none)))\\
    \>xx\=\kill
    \>\>eval\_cont\_list((list* C2 C3 ContTail) NewState))).\\
    eval\_cont\_list((list* C2 C3 ContTail) EState) $\rightarrow$ \lcomment{\code{C2.tag = 'expr}}\rule{0em}{3.5ex}\\
    \>\lcomment{Evaluating \code{C2} may produce a value directly, or it may prepend additional continuations}\\
    \>\lcomment{to \code{(list* ContTail)} and continue execution from there.  Eventually (assuming the evaluator}\\
    \>\lcomment{does not run out of fuel), we will reach a state where the pending continuation list is \code{(list* C3 ContTail)}}\\
    \>\lcomment{and the \code{val} field of \code{NewState} is the value from evaluating \code{(ast '(X + Y))}.  We skip the}\\
    \>\lcomment{details and continue after the evaluation of C2 and its children is complete.}\\
    \>(let (\=(NewState (\textrm{\color{black}as described in the comments above})))\\
    \>\>eval\_cont\_list((list* C3 ContTail) NewState).\smallskip\\
  %
    eval\_cont\_list((list* C3 ContTail) EState) $\rightarrow$ \lcomment{\code{C3.tag = 'binop1}}\rule{0em}{3.5ex}\\
    \>(let (\=(C4 (cont-expr :expr (ast '(receive Z -> Z end))))\\
    \>      \>(C5 (cont-binop2 \=:op '*\\
    \>      \>                 \>:left (estate->val EState)))\\
    \>      \>(NewState (update-estate->val EState 'none)))\\
    \>xx\=\kill
    \>\>eval\_cont\_list((list* C4 C5 ContTail) NewState)).\smallskip\\
  %
    eval\_cont\_list((list* C4 C5 ContTail) EState) $\rightarrow$ \lcomment{\code{C4.tag = 'expr}}\rule{0em}{3.5ex}\\
    \>(let (\=(C6 (cont-receive :clauses (list (ast '(Z -> Z)))))\\
    \>      \> (NewState (update-estate->val EState 'none)))\\
    \>\>eval\_cont\_list((list* C6 C5 ContTail) NewState)).\smallskip\\

    eval\_cont\_list((list* C6 C5 ContTail) EState) $\rightarrow$ \lcomment{\code{C6.tag = 'receive}}\rule{0em}{3.5ex}\\
    \>(let ((RecState\\
\> \> \> \> \> \>  (update-estate->val EState\\
\> \> \> \> \> \> \> \> ('receive :klst (list* C5 ContTail)\\
\> \> \> \> \> \> \> \> \> \> :clauses C6.clauses)))\\
    \>\>\lcomment{yield to the scheduler by returning the continuation list, wrapped inside the state}\\
    \>\>RecState).\smallskip\\
  %
    \lcomment{when the scheduler runs this process again, it makes the following call to eval\_cont\_list.}\rule{0em}{3.5ex}\\
    eval\_cont\_list((list* C7 C5 ContTail) EState) ->\lcomment{\code{C7.tag = 'receive2}}\\
    \>if \textrm{\color{black}there is a message in inbox matching \code{Z}}\\
    \>\>\textrm{\color{black}Dequeue the matching message
    binding the \code{val} field of \code{NewState} to the value of that message.}\\
    \>\>eval\_cont\_list((list* C5 ContTail) NewState)\\
    \>else\\
    \>\>EState  \lcomment{No matching message. Yield to the scheduler again.}\\
    \>end.\smallskip\\
  %
    eval\_cont\_list((list* C5 ContTail) Estate) $\rightarrow$ \lcomment{\code{C5.tag = 'binop2}}\rule{0em}{3.5ex}\\
    \>(l\=et ((ExprVal (c\=ase-match C5.op\\
    \>  \>               \>('* (* C5.left (estate->val EState)))\\
    \>  \>               \>\textrm{\ldots})))\\
    \>eval\_cont\_list(ContTail (update-estate->val EState ExprVal)).
  \end{FootCode}
  \caption{Evaluating \code{(X + Y) * (receive Z -> Z end)}}\label{fig:eval-cont}
\end{center}\end{figure}

\afterpage{\clearpage}

A few explanatory remarks about the code.  The AST to be evaluated comes from the
Erlang compiler front-end as described above.  For clarity and succinctness,
we write \code{(ast QuotedExpression)} to denote the AST for \code{QuotedExpression}.
Likewise, the evaluator has a tag-sum data structure to represent Erlang data values,
but we write, for example,  \code{(* C5.left RightValue)}, as if these values were
their Lisp counterparts, again for clarity and succinctness. 
The functions \code{cont-expr}, \code{cont-binop1}, etc. are continuation constructors
for the \code{expr} variant, the \code{binop1} variant, etc.

The continuation list of each process is paired with an \code{estate} (Erlang state) which stores aspects of the program state produced by the previous continuation, including the latest value retrieved by executing an expression, current bindings of variable names to values, module and logical world, as well as the outbox to be handed off to the scheduler. The inbox of a process is maintained by the scheduler rather than the evaluator.
The logical world is a map from names to modules,
where a module is a \code{defprod} containing the attributes and a map from function names to their Lisp AST clauses.

To evaluate a binary operation such as the multiplication in \code{(X + Y) * (receive Z -> Z end)},
the evaluator creates two continuations. The first, \code{C2} in Figure~\ref{fig:eval-cont},
is a continuation to evaluate \code{X + Y}.  The second, \code{C3}, is a \code{binop1} continuation
that has fields for the operation to be performed and the AST for the right operand.
Evaluation of a \code{binop1} continuation receives the value for the left operand from
the previous continuation (i.e.\ C2) and constructs two more continuations \code{C4} and \code{C5}.
Continuation \code{C4} evaluates the right operand.
Evaluation of \code{C5} receives the value for the right operand.
The operator and the value for the left operand are stored in the \code{op} and \code{left} fields
respectively of \code{C5}.  \code{C5} performs the operation and provides the result to the
next continuation.

The \code{receive} expression shows how the AST evaluator interacts with the scheduler. When the \code{receive} is first encountered, (\code{C6} in the example),
the evaluator wraps the remaining continuations along with the current \code{estate} in \code{RecState} and yields to the scheduler.

All process state is contained in \code{RecState}.
The \code{val} field holds the value generated by the previous continuation, which could possibly be \code{none}. When the scheduler runs this process again, it simply calls \code{eval\_cont\_list} on the
continuation list for the process obtained from \code{RecState}.
This starts by checking
to see if there is a suitable message in the process's inbox.  If so, the value from that
message is provided to the next continuation in the list.  Otherwise, the process yields to
the scheduler again to wait for new messages to arrive.

\subsection{Fuel}\label{sec:implement.fuel}
For our evaluator to be admissible in ACL2, we must show that it always terminates.
We give up immediately.
The most common use-case for Erlang is to implement reactive processes.
In the simplest form, the process waits to receive a request, processes the request,
and then calls itself to be ready for the next request.
By design, such a process \emph{never terminates}.
Thus, attempts to prove termination are doomed to failure.

Instead of proving termination, the continuation structure includes a \code{fuel} field, where \code{(natp fuel)}.
The evaluator decrements \code{fuel} for each new continuation,  
and exits with an out-of-fuel status if \code{(zp fuel)}.
In Section~\ref{sec:examples} we show how we can prove interesting properties of programs by showing that there
is an amount of fuel that is sufficient to complete specific tasks.

\section{Examples}\label{sec:examples}
We show two examples of proving properties of Erlang programs using our evaluator.
\begin{enumerate}
  \item Show that the sum of the natural numbers up to $N$ is $\frac{N^2 + N}{2}$.
  \item Show that Schwartz's parallel algorithm for reduce~\cite{schwartz1980ultracomputers} computes the sum of the values
    contributed by each worker process.
\end{enumerate}
The code for the Erlang front-end, our evaluator, and the examples in this section is on Github at\\
\rule{2em}{0ex}\urlc{https://github.com/KuterBora/Erlang-in-ACL2}

\subsection{\code{sum\_of\_nats}}
We show that for the Erlang function \code{sum\_of\_nats(N)}, if \code{N} is a natural number then
\begin{equation}\label{eq:def-sum-of-nats}\begin{array}{rcl}
  \code{sum\_of\_nats(N)} &=& \frac{1}{2}\left(\code{N}^2 + \code{N}\right)
\end{array}\end{equation}

The code is in the book \texttt{Erlang-in-ACL2/books/erl-arithmetic/sum\_of\_nats.lisp}.

The preconditions of the theorem are that \code{N} must be an Erlang AST of type \code{:integer}, and that the process’s logical world must contain the entry for \code{sum\_of\_nats}. Additionally, there must be enough fuel for the evaluation to terminate.

Our proof strategy is to introduce the corresponding function, \code{sum-of-nats} in Lisp,
and prove that if \code{N} is the Erlang representation of a natural number, then:
\begin{xcode}
  sum\_of\_nats(N) =\\
  \>(make-erl-val-integer :val (sum-of-nats (erl-val-integer->val N)))
\end{xcode}
In other words, the result of applying \code{sum\_of\_nats} to \code{N} is the
same as converting \code{N} from our representation of an Erlang integer to a Lisp integer,
applying \code{sum-of-nats} to that integer, and converting the result back to an Erlang integer.
Then, we can simply use the existing arithmetic books to prove the theorem for the Lisp \code{sum-of-nats}. 
The key functions and lemmas are:
\begin{description}
  \item{\code{sum-of-nats}:} the \code{sum\_of\_nats} function in ACL2 lisp.
  \item{\code{sum-test-world-p}:} predicate for a logical world that has a mapping for the \code{sum\_of\_nats} function in the local module. It makes no other claims about the world, i.e., there could be other function definitions.
  \item{\code{eval-sum-of-nats-induct}:} does a beta-reduction of \code{sum\_of\_nats(N)} for the case when \code{N} is a positive integer.
  \item{\code{eval-sum-of-nats-base-case}:}
    The base case of the above induction, when \code{N=0}.
  \item{\code{eval-sum-of-nats-inductive-case}:}
    The inductive step of the above induction, when \code{N} is greater than zero. This is the more difficult part of the proof, where evaluation needs to be stepped up to next recursive call with specific rewrite rules.

\end{description}
Now, we have enough machinery to prove that if the evaluation of \code{sum\_of\_nats(N)} has enough fuel,
then it returns\\
\rule{2em}{0ex}\code{(make-erl-val-integer :val (sum-of-nats (erl-val-integer->val N)))}\\
Furthermore, we show that if the fuel for the initial continuation is at least $8*(1 + \code{N})$, then
the evaluator will not run out of fuel.
From here, it is simple to show that \code{sum-of-nats(N)} matches the closed form formula
and therefore, with sufficient fuel for the evaluator, \code{sum\_of\_nats(N)} does as well.

While there were many lemmas in the proof, most were straightforward. 
We expect that the lemmas that``translate'' Erlang expressions into Lisp equivalents could be automated.
The main challenge here is that this translation requires the hypothesis that the evaluation does not encounter an
exception or out-of-fuel condition, i.e.,\ the result is well-formed.
This is a reasonable hypothesis, as we expect that verification of Erlang code will often be separated into arguments
about the well-formed case and arguments about error handling.
When trying to automate the well-formed case, we needed a reasoning that showed that if the result was well-formed,
then so was the value of each sub-expression -- until a \code{try-catch} expression, though there were no exception
handlers in this example. The difficulty was that
\begin{itemize}
  \item When rewriting a term, a rewrite rule can't introduce new hypotheses about formulas produced by the rewrite rule,
    i.e.,\ assertions about the sub-terms.
  \item We might hope to establish the hypotheses for rewriting the sub-terms by back-chaining, but this
    runs into a \code{:match-free} problem -- what term is my parent?
  \item Forward chaining works, but for only one level of the AST. As \texttt{:doc forward-chaining} explains:\\
    \rule{2em}{0ex}``\textit{Heuristic approval of each new addition is necessary to avoid infinite looping\ldots}''\\
    and these heuristics block forward-chaining from propagating the well-formed hypothesis to all the nodes of the AST.
\end{itemize}
One ``solution'' to these problems was simply to enable a large number of rewrite rules about ASTs.
This turned out to be impractical due to the many variants for each of the tag-sum types representing
Erlang ASTs and values. The rewriter can generate extremely large numbers of cases and grind to a halt.
We have tried some experiments using extended meta-functions with a simplified version of the evaluator.
The results look very promising. We need to try this with the full evaluator.

The measure function for \code{sum\_of\_nats}, i.e.\ $8*(1 + \code{N})$ was manually derived.
We believe that this could be automated in many cases.

Introducing the Lisp version of \code{sum\_of\_nats} simplified reasoning tremendously.
We need to examine more examples to find out if we should generate these functions automatically,
or if the need for such functions can be eliminated or greatly reduced if we provide
customized simplifiers for continuations and continuation lists.

\subsection{Reduce}

We implemented Schwartz's parallel algorithm for reduce~\cite{schwartz1980ultracomputers}
to compute the sum of values provided by workers each calling their local reduce function.
The algorithm organizes the processes as a tree, and the grand-total is produced at the
top of the tree. In Schwartz's approach, this value should be propagated back to each worker so that their call to \code{reduce} returns the grand total.
The reduce we use in the proofs is a constrained and simplified version of Schwartz’s algorithm. It does not propagate values back to each worker. This example is very much a demonstration that we can reason with processes. It also shows that there are many opportunities for improvement.

\begin{figure}[htbp]\begin{center}
  \begin{SmallCode}
    reduce(none, [], GrandTotal) -> GrandTotal;\\
    reduce(ParentPid, [], MyTotal) ->\\
    \>  \> ParentPid ! \{self(), MyTotal\};\\
    reduce(ParentPid, [ChildHd | ChildTl], LeftTotal) ->\\
    \> \> receive\\
    \> \> \> \>  \{ChildHd, RightTotal\} ->\\
    \> \> \> \> \> \> reduce(ParentPid, ChildTl, LeftTotal + RightTotal)\\
    \> \> end.
\end{SmallCode}
\caption{The simplified reduce}\label{fig:reduce}
\end{center}\end{figure}

We first define functions \code{wtree-p} and \code{create-wtree}, a recognizer and a constructor for processes that make up a reduce "worker tree" consisting of \code{n} nodes. Each node has a list of the pids for branches connected 
to subtrees that communicate with that node. They are ordered from the closest (and smallest indexed) such subtree to the furthest (and largest indexed). Each
worker must have a unique index; a natural number from 0 to n-1 in left-to-right order of the tree leaves. At this point in development, each worker calls the reduce function with its index, so the master process will receive the sum of all indices, as if it had called \code{sum\_of\_nats(n-1)}.

\begin{figure}[htbp]
    \centering
    \includegraphics[width=0.5\linewidth]{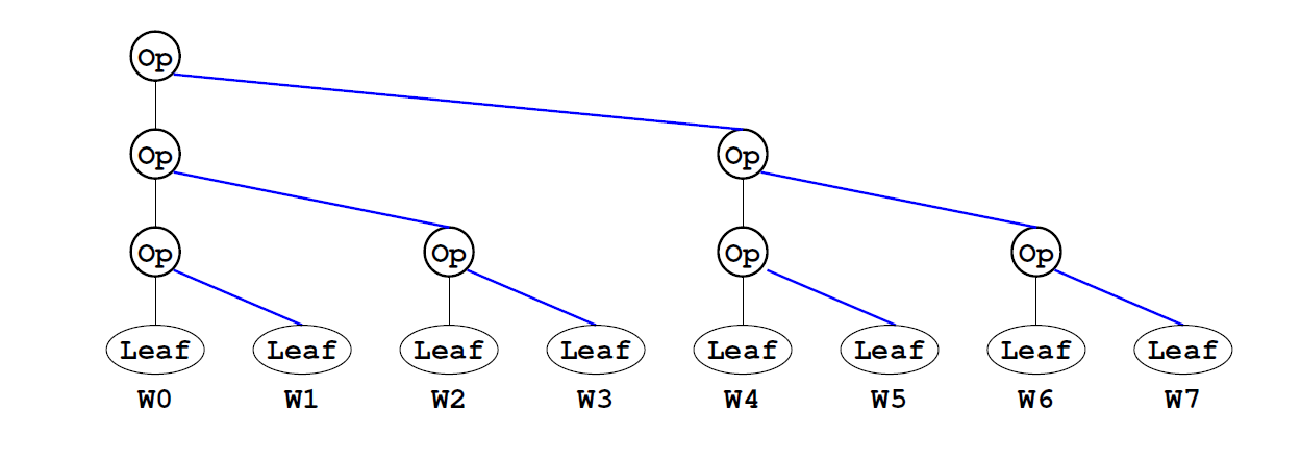}
    \caption{Worker Tree}
    \label{fig:worker-tree}
\end{figure}

To show that the grand-total is produced at the root node, we use an invariant; see\\
\rule{2em}{0ex}\texttt{Erlang-in-ACL2/books/reduce-v2/proofs/inv.lisp}.\\
In the current implementation, each process terminates when it sends a value to its parent.
The invariant states that the value held by the process when it reaches termination is the sum of the values at the leaves of the subtree for which the process is the root.
This implies that the value of the root of the tree, the process whose index is 0, upon
termination, is the sum of the values with which each process called \code{reduce}.

We have proven that if a worker tree satisfies the invariant, then the invariant still holds after delivering a message or running a process. We have also shown that if the invariant is satisfied and if there are no more non-stuttering actions left for the scheduler to take, then no process in the worker tree is blocked (i.e., no deadlocks). Using these facts, we proved that if the root process terminates, it will contain the sum of all indices. Currently, there is no guarantee that the reduce algorithm will terminate, though such a proof should be possible for this implementation using the fairness condition of our scheduler. This proof also assumes that every worker has already been spawned by the time reduce is called, which is not always the case in practice.

The proof of reduce shows that we can reason about parallel computations using our
continuation-passing-style evaluator.  The issues with needing to guide the ACL2 rewriter
carefully that we described for the \code{sum\_of\_nats} example also apply here.
We believe that this can be largely automated and greatly simplified, but that remains
as future work.

\subsection{The Evaluator is Executable}
    While the scheduler is abstract, it has an executable counterpart. The executable scheduler goes through the existing processes in order until it finds a runnable process or a pending message in an outbox. This makes it possible to run and test the concurrent Erlang evaluation in ACL2.
A very simple example of message passing is presented in Erlang-in-ACL2/scheduler/examples/Joe-Robert.lisp. In this example, two processes send messages to each other, acknowledge that they have received them, and then exit. A more complete reduce implementation, which sends the grand total back to every worker, is presented in Erlang-in-ACL2/scheduler/examples/reduce-v2.lisp. This implementation uses Erlang’s \code{fun} expressions (closures) instead of the inlined \code{+}, allowing the user to provide an arbitrary combine function.

As the executable scheduler runs, it prints the actions taken. When complete (or out of fuel), the scheduler returns the updated list of processes.
This can be very verbose. For testing purposes, it is better to retrieve only the exit values of each process. Helper functions for this are included in the files.
\section{Conclusions and Future Work}\label{sec:concl}
We have presented a continuation-passing style evaluator for Erlang in ACL2. Continuations are a natural choice for Erlang because they handle concurrency, communication, exceptions, and simple, ordinary sequential evaluation in a unified way.
ACL2 is a natural choice for reasoning about Erlang because many Erlang applications have stringent reliability requirements, while dynamic updates mean the code can change after deployment.  A formal verification tool for Erlang must be suitable for running regression tests in a timely manner. This is an area where ACL2 excels.

We demonstrated our evaluator by proving properties of two programs. 
The first was a simple, recursive function to compute the sum of the natural numbers up to \code{N}.
We showed that the Erlang function computed the same value (up to mappings between data representations) as a native ACL2 implementation.
From that, we showed that the value returned by the Erlang function matched a closed-form expression for the sum.
The second example was a parallel reduce. We used an invariant to show that it correctly computed the sum of the
values provided by each worker process.

\subsection*{Future Work}
In this paper, we have shown an evaluator for a large subset of Erlang.
Proofs are possible in this framework, and there is substantial room for improvement.
For segments of code where exceptions and process preemption do not occur, reasoning is simpler when the continuation-passing style is rewritten into more familiar Lisp expressions. We noted technical reasons that prevent these transformations from being performed automatically by the ACL2 waterfall. We are exploring the use of meta-functions and/or clause processors to automate these transformations.

Presently, reasoning about evaluations of Erlang programs requires calling the evaluator with sufficient fuel.
Manolios and Moore~\cite{manolios2003partial} present a way to use \code{defchoose} to obtain such an amount of
fuel for a tail-recursive function when the function terminates.
It seems likely that a similar approach could be used here.
A key difference is that when using recursive functions to implement reactive processes,
the intention is that the function \emph{never} terminates.
Instead, we want to reason about relationships between successive recursive calls.
This remains a topic for future research.

Our current scheduler only provides extremely weak fairness conditions. A weakly-fair scheduler would match the guarantees of the Erlang runtime and would allow us to reason about more realistic reactive programs.
Further work could explore Erlang's support for fault-tolerant computing.

Most software verification tools focus on sequential programs.
Concurrent programs are notorious for their Heisenbugs -- just thinking about possible execution interleavings
is rarely sufficient. Erlang is a functional language designed for implementing robust, concurrent software.
We expect that further development of verification frameworks, such as our work with ACL2, will enable
more practical methods for developing robust, concurrent software.

\subsection*{Acknowledgements}
We are grateful for the excellent feedback from the anonymous reviewers.
Pointing us to~\cite{manolios2003partial,greve2009assuming,greve2013step} was especially helpful.
Thanks for the hint!

\nocite{*}
\bibliographystyle{eptcs}
\bibliography{bib}
\end{document}